\documentclass[twocolumn, secnumarabic,  floatfix, aps, prl, nofootinbib, nobalancelastpage, longbibliography]{revtex4-2}

\usepackage{fontspec}
\usepackage{xr}
\usepackage[normalem]{ulem}
\usepackage{amsmath, graphicx, array, amssymb}
\usepackage[usenames,dvipsnames]{color}
\usepackage[colorlinks=true,allcolors=Black]{hyperref}
\usepackage{capt-of}

\def\bea{\begin{eqnarray}}
\def\eea{\end{eqnarray}}
\def\ben{\begin{equation}}
\def\bens{\begin{equation*}}
\def\een{\end{equation}}
\def\eens{\end{equation*}}
\def\benu{\begin{enumerate}}
\def\enu{\end{enumerate}}

\def\bei{\begin{itemize}}
\def\eei{\end{itemize}}
\def\beit{\begin{itemize}}
\def\eit{\end{itemize}}
\def\benu{\begin{enumerate}}
\def\enu{\end{enumerate}}

\def\1var{(\bx_1...\bx\N)}

\def\bx{{\bf x}}

\def\N{_{\sss N}}

\def\sph_int{ {\int d^3 r}}

\newcounter{edit}

\newcommand{\cmmnt}[1]{}

\def\N{\mathcal{N}}

\begin{document}
\title{Dominance of walls on the normalization correction for density functionals} 
\author{Wenlan Miao$^1$}
\author{Kiril Datchev$^2$}
\author{Adam Wasserman$^{1,3}$} 
\affiliation{$^1$Department of Physics and Astronomy, Purdue University, West Lafayette, IN 47907, USA}

\affiliation{$^2$Department of Mathematics, Purdue University, West Lafayette, IN 47907, USA}

\affiliation{$^3$Department of Chemistry, Purdue University, West Lafayette, IN 47907, USA}

\begin{abstract}
The exact ground state density of an electronic system integrates to the number of electrons, but semiclassical analysis shows that changing this constraint can compensate for errors from approximate functionals, and lead to improved energies. Typically, the main errors come from those regions of space where the density varies fastest, and these are caused by singularities of the external potential. Two main types of singularities include Coulomb singularities and walls. Another important source of error is derivative discontinuities in the energy as a function of number of electrons. We discuss general conditions under which wall singularities are the dominant ones, and accurate normalization corrections can be derived   just from them, ignoring other effects. 
\end{abstract}
\maketitle

\section{Introduction}

Density Functional Theory (DFT) is one of the main tools for calculating energies of molecules and materials. Every year, tens of thousands of papers in physics, chemistry, and material science use DFT to support and explain experiments in which electronic structure is important. But only a small fraction of these investigate the fundamentals of DFT. In these fundamentals, an increasingly central role has been played by semiclassical asymptotics. In the original papers \cite{HohKoh-PR-64,KohnWandShamLJ}, this is implicit in the motivation from gases of slowly varying density, while in the early rigorous papers \cite{LiebSimon1973TF, Lie-RMP-81}, this shows up as a limit as the number of particles goes to infinity, and such limits have continued to be important in the mathematical work \cite{Fournais2018, FraMerSie-LMP-23,Nguyen2024, DeleporteLambert2025,  OAI:Generalized-ionization-energies-for-full-Coulomb-atoms-September-24-2026}. In the development of practical approximations the relevance of semiclassical asymptotics has been only gradually made more explicit, especially by the recent work of Burke, Perdew, and others  \cite{Bur-FD-20, BerBur-JPA-20, OkuBur-arxiv-21, 10.1063/5.0283429, ClayEtAl2026ApproxNorm}.

In \cite{ClayEtAl2026ApproxNorm} it has been observed that semiclassical analysis can yield a simple normalization correction that improves, and sometimes greatly improves, accuracy. Specifically, given an approximation $\widetilde E(N)$ to an exact energy $E(N)$, where $N$ is the number of particles, we look for an adjusted number of particles $\widetilde N = N + \Delta N$ which improves the accuracy in the sense that
\begin{equation}\label{e:main}
|\widetilde E(\widetilde N) - E(N)| \ll |\widetilde E( N) - E(N)|.
\end{equation}
Typically the approximation $\widetilde E$ relies on the density being suitably slowly varying, so we expect the most important corrections to come from regions of space where the density varies fastest. Such regions are caused by singularities of the external potential.

The two main kinds of singularities that arise are Coulomb singularities and walls. Thus we expect our corrections to be useful when these are present. Of course all molecules have nuclei, each of which comes with a Coulomb singularity, and electrons in cavities are surrounded by walls.  

Without going into the active area of practical applications for cavities (see notably the recent work on polariton chemistry \cite{yuen2025polariton}), this paper gives general conditions under which wall singularities are the dominant ones, and accurate normalization corrections can be derived just from them, ignoring other effects. We show that not only Coulomb singularities, but also derivative discontinuities of the energy, are  comparatively negligible. We work with the paradigm example of a density functional, the Thomas--Fermi(TF) functional \cite{Thomas_1927,Fermi1927}. We give a complete derivation and proof of our correction for one-dimensional cavities, and  give examples which illustrate the results for more general problems. We present numerics for relative errors, using the most natural zero energy for every problem. Absolute errors, which are independent of the zero, give similar results and are presented in the SM.

We begin with an explicit family of examples in one dimension, the P\"oschl--Teller family. This demonstrates the robustness of our general results in the absence of any scaling or virial theorem, and in fact this situation is the most favorable for our method, leading to  improvements in accuracy of multiple orders of magnitude.  

To show the dominance over derivative discontinuities, we consider the hemisphere cavity, which exhibits the most severe derivative discontinuities of any cavity, due to its high degeneracies. This example shows substantial variation in accuracy between filled and unfilled shells, but nevertheless  the normalization correction gives an order of magnitude improvement in the observed  numerical errors.

To compare the effect of a Coulomb singularity and a wall in three dimensions, we finally consider a Bohr atom in a round cavity.  We find that a correction derived purely from the wall, ignoring the nucleus and the derivative discontinuities, is again accurate in the many-electron limit.

Thus we establish the broad applicability of the wall normalization correction, even in the face of competing  singularities, both in the potential and in the energy.

\section{Universality of dominance of walls in 1d}

\subsection{P\"oschl--Teller potentials with walls}

The P\"oschl--Teller potential is a standard exactly solvable model with simple explicit bound states \cite{RosenMorse1932Vibrations}. Our previous results for one-dimensional systems  \cite{ClayEtAl2026ApproxNorm} derive the normalization correction  of $\frac14$ particle  per wall, when the potential is fixed. But in this model we have a rich dependence on the coupling constant, with no scaling or virial theorem, and hence it is not obvious that the same correction will work in all regimes. In this section, we show that it does, and moreover the gain in accuracy is uniformly large. 
 
Let
\begin{equation}\label{e:ptdef}
v(x)=\begin{cases}
    -D\,\mathrm{sech}^2x, \quad & \text{when }x\geq0,\\
    \infty,&\text{otherwise}.    
\end{cases}
\end{equation}

\begin{figure}[h]
    \centering    \includegraphics[width=0.7\linewidth]{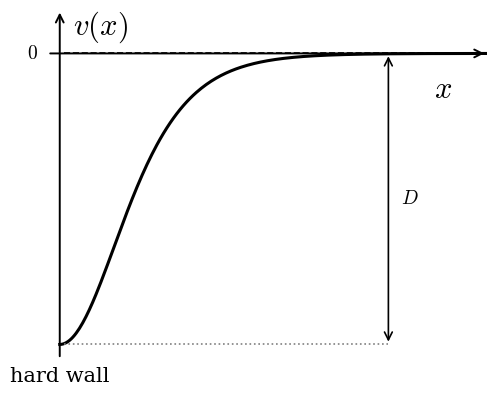}
    \caption{Half Pöschl--Teller with depth $D$}
    \label{fig:placeholder}
\end{figure}

For the hard-wall half Pöschl--Teller problem, the exact single-particle eigenvalues are
\begin{equation}
\mathcal E_j =  - \frac{1}{2}\bigl(\lambda - (2j-1)\bigr)^2, 
\qquad j = 1,2,3\ldots,
\end{equation}
where $D$ is the depth of the potential,
$$D = \frac{\lambda(\lambda+1)}{2}.$$

The maximum number of states depends on $\lambda$, $$j_{\max} = \left\lceil \frac{\lambda + 1}{2} \right\rceil-1.$$
From this relationship we can get the minimum value of $\lambda$ and derive $\Delta N$ by the WKB approximation \cite{Friedrich2017}. In the classically allowed region $[0,x_t=\operatorname{arcosh}\!\left(\frac{\sqrt{2D}}{(\lambda-2j+1)}\right)]$, the integration can be written as:
\begin{equation}
\begin{aligned}
     \int_0^{x_t}\frac{dx}{\pi}\sqrt{2(\mathcal E-v_D(x))}&=\frac{\sqrt{\lambda(\lambda+1)}-(\lambda-2j+1)}{2}\\&= j-\frac{1}{4}
+\frac{-1}{4\lambda(\sqrt{1+\frac{1}{\lambda
}}+1)^2}.
\end{aligned}
\end{equation}

Since the bound-state condition requires
$\lambda> 2j-1$, $O(\lambda^{-2})$ is no larger than
$O(j^{-1})$, and therefore remains part of the WKB remainder for all scalings. Since $j$ is a positive integer, we can read the Maslov index \cite{MaslovFedoriuk1981} $\nu=\frac{1}{4}$ from 
\begin{equation}
    j-\frac14-\frac{1}{16\lambda}+O(\lambda^{-2})= j-\nu+O(j^{-1}).
\end{equation}

Therefore, the normalization correction is
\[
\Delta N=\frac12-\nu=\frac14.
\]

For $N$ occupied bound orbitals, the exact many-body energy is
\begin{equation}
E(N) = \sum_{j=1}^{N} \mathcal E_j
=\lambda N^2-\frac{2}{3}N^3+\frac{\lambda}{2}N+\frac{1}{6}N-ND.
\end{equation}

Meanwhile,   solving the TF equation yields the  following expression for the TF  energy:
\begin{equation}
\widetilde{E}(N)
=\lambda N^2-\frac{2}{3}N^3+\frac{\lambda N^2}{\sqrt{\lambda(\lambda+1)}+\lambda}-ND.
\end{equation}

Thus, taking $\Delta N=1/4$ leads to additional  cancellation in $\widetilde E(\widetilde N) - E(N)$ relative to  $\widetilde E(N) - E(N)$, and we obtain \begin{equation}\label{e:ptmain}
    \frac{\widetilde{E}(\widetilde{N})-E(N)}{\widetilde{E}(N)-E(N)}=O\left(\frac{1}{N}\right).
\end{equation}

Equation \eqref{e:ptmain} is our main rigorous result for this model. It shows that the gain in accuracy of $O(N^{-1})$ is uniform with respect to $\lambda$, i.e. uniform in all regimes of the coupling constant.

\begin{figure}[h]
    \centering
    
\includegraphics[width=1\linewidth]{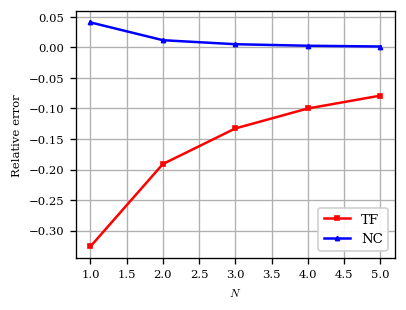}
   
\includegraphics[width=1\linewidth]{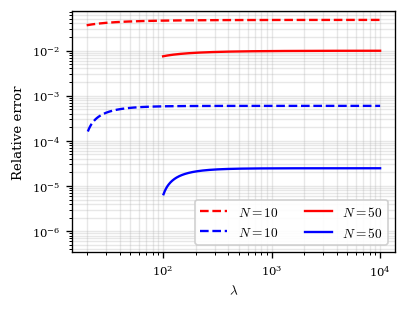}
  
    \caption{Relative errors of the TF and NC in the
P\"oschl--Teller well \eqref{e:ptdef} as a function of
$N$ at fixed $\lambda=15$ (top) and as a function of
$\lambda$ at fixed $N$ (bottom).
In the bottom panel, dashed and solid curves correspond
to $N=10$ and $N=50$.
    The normalization correction improves TF by almost 3 orders of magnitude for all cases.}
    \label{fig:ptenergies}
\end{figure}

Figure \ref{fig:ptenergies} illustrates numerically how the the relative errors change with $\lambda$ for fixed
$N$. Since the maximum number of bound states increases with $\lambda$,
varying $\lambda$ changes the relative occupation of the potential well.
Near the minimum allowed value of $\lambda$, the particles occupy a large
fraction of the available bound states. As $\lambda$ increases, the number
of available bound states increases, and the same $N$ particles occupy only the lower energy states.
The normalization correction improves the Thomas-Fermi energy in both regimes. 

\begin{figure}[h]
    \centering
    \includegraphics[width=1\linewidth]{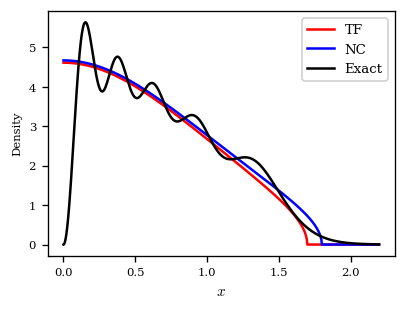}
    \caption{Densities  for five electrons in the  P\"oschl--Teller well \eqref{e:ptdef}, with $N=5,\lambda =15 $. The normalization-corrected density is a better approximation, on average, even though it is still missing the quantum oscillations. This also holds for more general values of $N$ and $\lambda$: see the SM \cite{SM}.}
    \label{fig:ptdensity}
\end{figure}

Figure \ref{fig:ptdensity} shows the effect of the normalization correction on the Thomas--Fermi density. Just as was observed for the particle-in-a-box in \cite{ClayEtAl2026ApproxNorm}, the corrected density better approximates the true one on average, away from the walls. An intriguing new feature is that the largest differences with uncorrected Thomas--Fermi show up in the tail, even though this is as far as possible from the wall which was used to derive the correction. 
 
\subsection{Boxes with general potentials}
More generally, we show that the normalization correction
$\Delta N=\frac{\omega}{4}$ is universal for Hamiltonians
$-\frac{1}{2}\frac{d^2}{dx^2}+v(x)$
in a box $[0,L]$, where $\omega$ is the number of walls.
We require only that
\[
|v(x)|\leq\frac{A}{x},
\]
for some constant $A>0$.

To obtain exact energy levels, assume without loss of generality that all energy levels are positive (we can always add a constant to $v$ to arrange this). For  $\psi$ such that $-\frac 12 \psi'' + v\psi = \mathcal E \psi$ with $\mathcal E >0$, $\psi(0) =0$,  
introduce  Pr\"ufer variables  $u$ and $\varphi$ (these are a kind of polar coordinates in phase space \cite{Bennewitz2020,Kiselev1998}) defined by the equations
\[
 \sqrt {\mathcal E} \psi = u \sin \varphi, \quad \tfrac 1 {\sqrt 2} \psi' = u \cos \varphi, \quad \varphi(0) = 0.
\]
Differentiating the equations, solving for $\varphi'$, and integrating from $0$ to $x$, yields
\begin{equation}\label{e:phiexp}
 \varphi(x) = \sqrt {2\mathcal E}x- \tfrac  {\sqrt 2} {\sqrt {\mathcal E}} \int_0^xv \sin^2 \varphi.
\end{equation}
Apply \eqref{e:phiexp} with $\psi$, $\mathcal E$ replaced by $\psi_j$, $\mathcal E_j$, where $\psi_j$ is the bound state corresponding to energy $\mathcal E_j$, with the energies numbered $\mathcal E_1, \mathcal E_2, \dots$. Then the corresponding $\varphi_j$ obeys 
\begin{equation}\label{e:phijpi}
\varphi_j(L) = j\pi. 
\end{equation}

Plugging \eqref{e:phijpi} into \eqref{e:phiexp} and solving for $\sqrt{\mathcal E_j}$ gives
\begin{equation}
 \sqrt {\mathcal E_j} = \frac {\pi j}{2 \sqrt 2 L}\Bigg(1 + \sqrt{1+\frac{8L}{\pi^2 j^2}\int_0^L v \sin^2\varphi_j dx}\Bigg).
 \label{e:general energy level}
\end{equation}

The attractive case ($v \to -\infty$ as $x \to 0$)  is unattractive here because the TF energies are infinite. But the repulsive case is quite attractive and this is the one we consider: we now show that the contribution of $v$ is of lower order.

When $v(x)=0$, 
\[
\widetilde{E}(N)=\frac{N^3\pi^2}{6L^2}.\]

As $v(x)$ increases from $0$ to $\frac{A}{x}$, $\widetilde{E}(N)$  gets an extra term $O(N\log N)$ from the potential: see the S2.2\cite{SM}.
Then, with $\widetilde{N}=N+\frac{1}{4}$,
\begin{equation}
    \begin{aligned}
        &\widetilde{E}(N)=
\frac{\pi^2N^3}{6L^2}+O(N\log N),\\
&\widetilde{E}(\widetilde{N})
=
\frac{N^3\pi^2}{6L^2}+\frac{N^2\pi^2}{4L^2}+O(N\log N).
    \end{aligned}
\end{equation}

From \eqref{e:general energy level}, the exact energy for $N$ states is:
\[
E(N)=\sum_{j=1}^{N}\mathcal{E}_j=\frac{N^3\pi^2}{6L^2}+\frac{N^2\pi^2}{4L^2}+O(N^{1+\alpha}), 
\]
for fixed $\alpha>0$. Thus,
\begin{equation}
   \frac{\widetilde{E}(\widetilde{N})-E(N)}{\widetilde{E}(N)-E(N)}=O(N^{\alpha-1}). 
   \label{e:ratio}
\end{equation}

When $\alpha \to0$, this error approaches $O(N^{-1})$.
Thus the normalization correction gives the leading correction $N^2\pi^2/4L^2$ and the terms of the repulsive potential become lower orders.

\begin{figure}[h]
    \centering 
\includegraphics[width=0.7\linewidth]{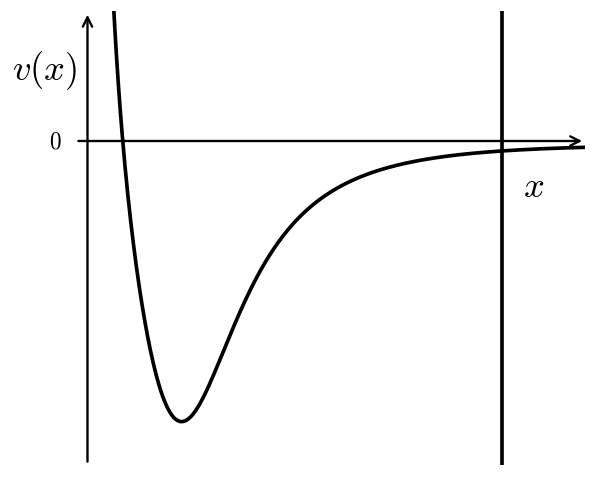}
    \par\vspace{0.75em}
    \begin{minipage}{0.5\textwidth}
        \includegraphics[width=1\linewidth]{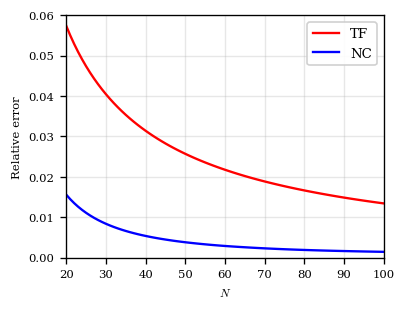}
    \end{minipage}
    \caption{Relative errors of the TF and NC approximations for 
$v(x)=x^{-1}-3[(x-1)^2+1]^{-1}-0.1$, 
in a one-dimensional box of length $L=5$. Consistent with the prediction of Eq.~\eqref{e:ratio}, even for this singular 1d potential, NC with $\Delta N=1/4$ still improves the TF with nearly an order of magnitude.}
    \label{fig:placeholder}
\end{figure}

\section{Wall vs. derivative discontinuities}

Derivative discontinuities pose a ubiquitous challenge for DFT, because local and semi-local functionals struggle to approximate them, leading to common errors \cite{GiuVig-BOOK-05, Cohen2012Challenges,UllrichWasserman2026} . They arise in the exact theory when the definition of $E(N)$ is extended to noninteger $N$. As explained in \cite{PerdewEtAl1982}, this extension must be done by piecewise linear interpolation, and thus each derivative discontinuity is given by a difference of slopes. In the noninteracting case, the difference of slopes at $N$ equals the Kohn--Sham gap at $N$, given by the difference of energy levels, i.e. $\mathcal E_{N+1} - \mathcal E_N$.

\begin{figure}[h]
    \includegraphics[width=1\linewidth]{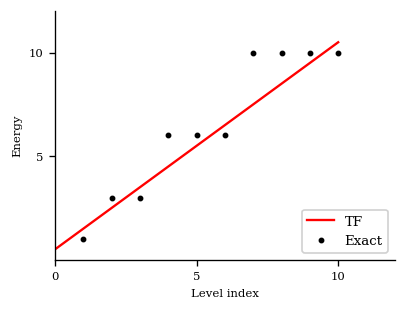}
    \caption{Energy levels of hemisphere. The black dots are the exact energy levels of the unit hemisphere, and the red line is the Thomas--Fermi approximation. }
    \label{fig:hemisphereenergies}
\end{figure}

The simplest and most extreme example with walls is noninteracting particles in a hemisphere of radius $R$. The energy levels are  
\begin{equation}\label{e:hsenergies}
    \frac 1 {R^2}, \frac 3 {R^2}, \frac 3 {R^2}, \frac 6 {R^2}, \frac 6{R^2}, \frac 6 {R^2}, \dots
\end{equation}
with the $l^\text{th}$ shell having degeneracy $l$ and energy $l/R^2$ greater  than the one before. Meanwhile, the Thomas--Fermi approximation $\widetilde E(N) = N^2/2R^2$ gives approximate  energy levels
\[
\widetilde {\mathcal E_j} = \widetilde E(j) - \widetilde E(j-1) 
= \frac 1 {2R^2}(2j+1),
\] 
see Figure \ref{fig:hemisphereenergies}.

The example is most extreme in the sense that, as shown next, the orders of growth of degeneracies and jumps are both the largest possible.

\subsection{Orders of growth of degeneracies and jumps} 

Let $M$ be any 2 dimensional cavity or surface, let $N(\mathcal E)$ be the number of energy levels up to energy $\mathcal E$, including degeneracies. This is known as the counting function or staircase function. The Weyl law   \cite[Theorem 3.3.4]{LevitinMangoubiPolterovich2023} states that the number of states of energy not exceeding $\mathcal E$ is:
\begin{equation}
    N(\mathcal E)=\frac{\text{Area}(M)}{2\pi}\mathcal E+O(\mathcal E^{\frac{1}{2}}), \qquad \text{as }\mathcal E \to \infty.
\end{equation}
The counting function provides an upper bound for the degeneracy: $N(\mathcal E)-N(\mathcal E-1)=O(\mathcal E^{\frac{1}{2}})$. Here, $1$ in $\mathcal E-1$ can be any constant $\Delta \mathcal E$, since the constant can be absorbed into lower order terms of $O(\mathcal E^{\frac{1}{2}})$.  Moreover, $\mathcal E_k\sim 2\pi k/{\text{Area}(M)}$, so the degeneracy bound becomes $O(k^{\frac{1}{2}})$.

When $M$ is a hemisphere,  let $l$ be the shell of the $k^{\text{th}}$ energy level. The degeneracy is $g(l)=l$, so  the total number of states from the first to the  $l^{\text{th}}$ shell is $l(l+1)/2$. Hence, $k$ obeys
\begin{equation}
    \frac{l(l-1)}{2}+1\leq k\leq \frac{l(l+1)}{2}
\end{equation}
so $k$ is at the order of $l^2/2$.
Thus, $g(l)=l \sim \sqrt{2k}$, saturates the upper bound of degeneracy. 

The analysis of jumps is similar. For a general $M$,  Let $N_A=\text{Area}(M)\mathcal E_A/2\pi+O({\mathcal E}_A^{\frac{1}{2}})$ be the number of states up to ${\mathcal E}_A$ and $N_B$ for the number of states up to ${\mathcal E}_B$. Suppose $N_B -N_A = 1$. Then,
\begin{equation}
    1= N_B-N_A=\frac{\text{Area}(M)}{2\pi}({\mathcal E}_B-{\mathcal E}_A)+O({\mathcal E}_B^{\frac{1}{2}})+O({\mathcal E}_A^{\frac{1}{2}}).
\end{equation}
Hence, the jump between these two energy levels is 
\begin{equation}
    {\mathcal E}_B-{\mathcal E}_A=O({\mathcal E}_B^{\frac{1}{2}})+O({\mathcal E}_A^{\frac{1}{2}}).
\end{equation}
Since ${\mathcal E}_A\le{\mathcal E}_B$, both ${\mathcal E}_A^{\frac{1}{2}}$ and the constant can be absorbed into $O({\mathcal E}_B^{\frac{1}{2}})$. Thus the jump is 
$O({\mathcal E}_B^{\frac{1}{2}})=O(k_B^\frac{1}{2})$.  For the hemisphere, the jump from shell $l-1$ to shell $l$ is 
\[\mathcal E_B - \mathcal E_A = l/R^2 \sim \sqrt{2k},\]
Thus, the hemisphere also saturates the maximum order of jump.


\subsection{Total energies}

For this system we have $|\Omega|=2\pi R^2, |\partial \Omega|=2\pi R$, $\widetilde E(N)=AN^2,\Delta N=BN^{\frac{2}{3}}$. $A=\pi/|\Omega|, B=|\partial \Omega|/3\sqrt{|\Omega|\pi}$.
Then the expressions for the TF energy and normalization correction(Table~III of\cite{ClayEtAl2026ApproxNorm}) are:
\begin{equation}
    \begin{aligned}
        \widetilde{E}(N)&=\frac{1}{2R^2}N^2\\
        \Delta N&=\frac{\sqrt{2}}{3}N^{\frac{1}{2}}
    \end{aligned}
\end{equation}
For the explicit eigensum with $l=\lceil \frac{\sqrt{8N+1}-1}{2}\rceil$, suppose $1\leq f \leq l$ particles are on the highest shell $l$, we have
\begin{equation}
     E(N)=\frac{1}{2R^2}N^2+\frac{\sqrt{2}}{3R^2}N^{\frac{3}{2}}+r(N,f)
\end{equation}
The remainder is
\begin{equation}
\begin{aligned}
r(N,f)=\frac{1}{6R^2}\Bigg[
&\frac{N(1-8f)}
{\sqrt{8N+1-8f}+\sqrt{8N}}\\
&+f\left(2\sqrt{8N+1-8f}+3-3f\right)
\Bigg]
\end{aligned}
\end{equation}
From the expressions, we can tell that the TF approximation only matches the leading term of the exact energy. However, the normalization-corrected method covers the subleading term and part of the remainder. Since $1<f<l=O(N^{\frac{1}{2}})$, the remainder oscillates as the particles begin to fill successive shells. The normalization-corrected method fixes part of this oscillation and pushes the error to a lower order.

Although the remainder depends on $f$, the order of the ratio between relative errors of NC and TF is bounded independently of
the shell occupation:
\begin{equation}
    \frac{\widetilde{E}(\widetilde{N})-E(N)}{\widetilde{E}(N)-E(N)}=\frac{O(N)}{O(N^{\frac{3}{2}})}=O\left(\frac{1}{\sqrt{N}}\right)
\end{equation}

\begin{figure}[h]
    \centering
\includegraphics[width=0.9\linewidth]{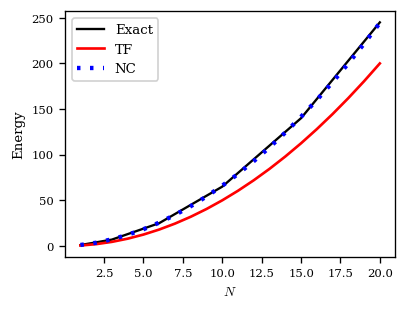}
        \includegraphics[width=0.9\linewidth]{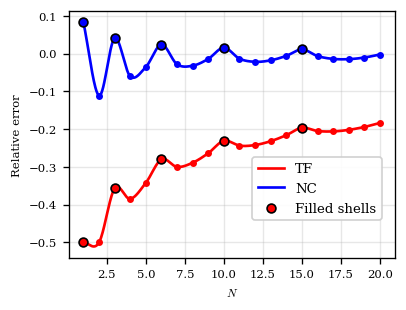}
    \caption{Energies and relative errors for the unit hemisphere.
In the top panel, the exact energy (black) exhibits
derivative discontinuities at closed shells. The NC energy (blue) follows the exact energy while the TF energy (red) deviates significantly. In the bottom panel, the relative errors of both
approximations oscillate due to the shell structure.
The NC gives an order of magnitude improvement to TF results.}
    \label{fig:hemisphere}
\end{figure}

In summary, although NC does not capture the derivative
discontinuities in the exact energy, it reduces the relative error by roughly an order
of magnitude, as shown in Fig.~\ref{fig:hemisphere}. Thus, the wall dominates the effect of derivative discontinuities.

\section{Atom in a cavity: wall vs. Coulomb and derivative discontinuities} 

In three dimensions, it is natural to consider a Coulomb potential confined in a spherical cavity \cite{Laughlin2002}, since this system combines a Coulomb singularity of strength $Z$ with a highly degenerate spectrum.  When $Z$ changes with $N$, the hard wall lies in the classically forbidden region for all except extremely small values of $R$. Such small radii are not physically relevant, since they would place the wall inside the atomic core region. We therefore keep $Z=1$. 

\begin{figure}[h]
    \centering
    \includegraphics[width=1\linewidth]{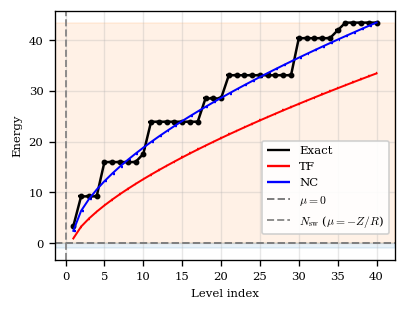}
    \includegraphics[width=1\linewidth]{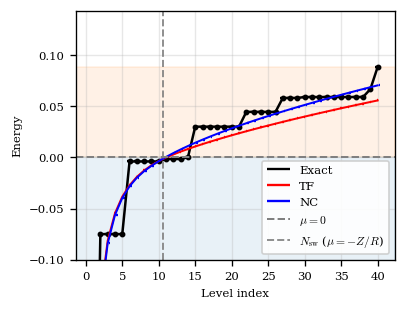}
    \caption{Energy levels for the Coulomb potential in a spherical box of $R=1$(top) and $R=20$(bottom). The black line shows the exact energy levels, while the red and blue smooth curves show the TF and NC approximations. The negative energy levels lie in the blue region and are mainly determined by the Coulomb potential, while the positive energy levels lie in the orange region and are mainly determined by the wall. The horizontal dashed line marks the  chemical potential ($\mu=0$), and the vertical dashed line marks $\widetilde N_{\mathrm{switch}}$. }
    \label{fig:coulomb energy levels}
\end{figure}

In spherical coordinates, 
\begin{equation}
    v(r)=\begin{cases}
        -\frac{1}{r}+\frac{1}{R}, &\text{when }0<r<R,\\
        \infty,&\rm otherwise.
    \end{cases}
\end{equation}
\begin{figure}[h]
    \centering     \includegraphics[width=0.7\linewidth]{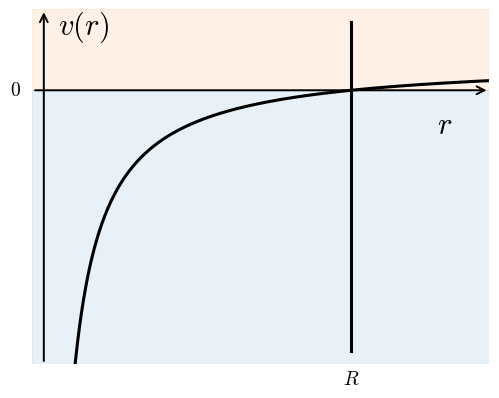}
    \caption{Coulomb potential in a spherical cavity with radius $R$, orange area is mainly affected by the wall, blue area is mainly affected by the Coulomb singularity.}
    \label{fig:placeholder}
\end{figure}
The spherical cavity introduces a competition between
the Coulomb singularity and the hard wall.
As shown in Fig.~\ref{fig:coulomb energy levels},
the negative energy levels are mainly governed by
the Coulomb potential, whereas the positive energy
levels are increasingly dominated by the hard wall.
To characterize this feature, we define
$N_{\rm switch}$ as the interval between the indices
of the last negative and the first positive energy
levels in the exact spectrum.
For the TF approximation, the corresponding particle number is
\[
\widetilde{N}_{\rm switch}
=\frac{(ZR)^{3/2}}{6\sqrt{2}},
\]
where $\mu=0$ and the TF energy reaches its minimum. The energy levels beyond $\widetilde{N}_{\rm switch}$ are increasingly affected by the wall singularity.

As shown in Figure~\ref{fig:coulomb_energy}, we compare the Scott correction~\cite{Scott1952TFAtom, Schwinger1980TFLeadingCorrection}
$$\widetilde{E}_{\mathrm{Scott}}(N)=\widetilde{E}(N)+\frac{1}{4},$$
with the normalization correction for the empty cavity from Table~III of \cite{ClayEtAl2026ApproxNorm}
\[
\Delta N=\frac18\left(\frac{9\pi}{2}\right)^{2/3}N^{2/3}.
\]
When $R$ is small,
$\widetilde{N}_{\rm switch}$ is close to zero, and the normalization-corrected energy is
close to the exact energy, while the Scott correction
does not give a noticeable improvement. In this case, the wall is
more important than the Coulomb
singularity. For large $R$, $\widetilde{N}_{\rm switch}$ is larger. Before reaching $\widetilde{N}_{\rm switch}$,
the Coulomb singularity dominates, and the Scott correction gives the most
accurate result. As $N$ increases, the wall becomes more
important, and the normalization-corrected method eventually gives a larger improvement
than the Scott correction.

The competition between the Coulomb singularity and
the wall is also reflected on the densities. In the wall--dominated region ($N>\widetilde{N}_{\rm switch}$), the NC density is closer to the exact density while in the Coulomb--dominated region ($N<\widetilde{N}_{\rm switch}$), the NC density
deviates further from the exact density, as shown in Figure \ref{fig:coulomb_density}.

In addition, in this highly degenerate system, derivative discontinuities exist. Consider the average spacing ${\mathcal E}/N$, where ${\mathcal E}$ is the Fermi energy and $N$ is the number of energy levels, including degeneracies. If there is no degeneracy, the number of distinct energy levels equals the number of energy levels, which can be expressed by the counting function $N({\mathcal E})=C{\mathcal E}^{3/2}+O({\mathcal E})$, and the average spacing is ${\mathcal E}/N=C^{-1}{\mathcal E}^{-1/2}+O({\mathcal E}^{-1})$. When the system is degenerate, the number of distinct energy levels is smaller than $N({\mathcal E})$, and hence the average spacing satisfies ${\mathcal E}/N\geq{\mathcal E}/N({\mathcal E}) = C^{-1}{\mathcal E}^{-1/2}+O({\mathcal E}^{-1})$. Here, we did not compare the  derivative discontinuities with the wall in the absence of the Coulomb potential. However, as shown in Fig. \ref{fig:coulomb_energy}, the derivative discontinuities do not cause significant oscillations in the relative error.

In summary, although there are a few states dominated by the Coulomb potential, the effect of the wall eventually dominates as $N$ becomes large. Although both derivative discontinuities and the Coulomb potential are present in this system, we can still improve the TF approximation with NC ignoring those effects.

\section{Conclusion}

The results  of \cite{ClayEtAl2026ApproxNorm} and the present paper demonstrate the power of the normalization correction in DFT, and also its simplicity. This paper shows that walls make the correction especially simple, by reducing competing effects to lower order. The correction is derived in the semiclassical limit $N \to \infty$, but yields great improvements for finite, and sometimes even quite small, values of $N$, in confirmation of the often-quoted `principle of unreasonable utility of asymptotic estimates' \cite{Schwinger1980TFLeadingCorrection}.

This is shown above quantitatively in the following cases, including competing effects of singularities in the potential and derivative discontinuities in the energy function. For P\"oschl--Teller potentials on the half line, general potentials in a 1D box, and hemispheres, the general improvement \eqref{e:main} to Thomas--Fermi can be formulated rigorously as
\[
\frac{\widetilde E(N + \Delta N) - E(N)}{\widetilde E(N) - E(N)} = O(N^{-\beta})
\]
for suitable $\beta>0$, generalizing \cite[Table III]{ClayEtAl2026ApproxNorm}. Numerically, the normalization correction in each case yields a gain of one or several orders of magnitude. For the Coulomb potential in a cavity, there is a similar gain, even though both competing effects are present simulataneously. 

Moreover, in 1D we have the general formula $\Delta N = w/4$, where $w$ is the number of walls. This was first derived and proven for a fixed smooth potential in \cite{ClayEtAl2026ApproxNorm}, and is shown in this paper to hold also in the presence of a variable coupling constant and Coulomb--like singularity.

Future work will investigate the next most important contributors to the correction, those which must be used in the absence of walls. Specifically, less powerful singularities such as the Coulomb singularity, and derivative discontinuities in energy functions, not just the total energy but energy components, including exchange and correlation.

As we continute to explore the utility of asympotic expansions, it will be important to supplement the study of fixed Hamiltonians in the limit $N \to \infty$ with that of  other semiclassical limits. The recent study of Perdew~\cite{10.1063/5.0283429} emphasizes Planck's constant tending to zero and mass tending to infinity.

Another important problem is to understand the effect of normalization correction on the density.  Even though the integral of the normalization-corrected density over all of space equals $N+ \Delta N$ instead of $N$, and even though the quantum oscillations are missing, the local behavior away from the walls shows improvement.  A remaining challenge is to derive and demonstrate this improvement precisely, especially in higher dimensions.

{\em AI Use Disclosure:}
We used Chatgpt 5.6 and 6.2 Sol, and Cursor, to do some of the calculations, which we checked with Mathematica or by hand. They also helped with the coding, with the style and fontsize of the figures, and with finding \cite{Laughlin2002}. 

{\em Data availability:} The data that support the findings of this article are openly available \cite{zenodo}.

{\em Acknowledgments:} W.M. and A.W. were supported by NSF Award No. CHE-2306011.  K.D. was supported  by a  Simons Foundation Collaboration Grant for Mathematicians.   Thanks also to Vienna Cafe for warm hospitality. 



\clearpage
\onecolumngrid

\begin{center}

\includegraphics[
    width=1\linewidth
]{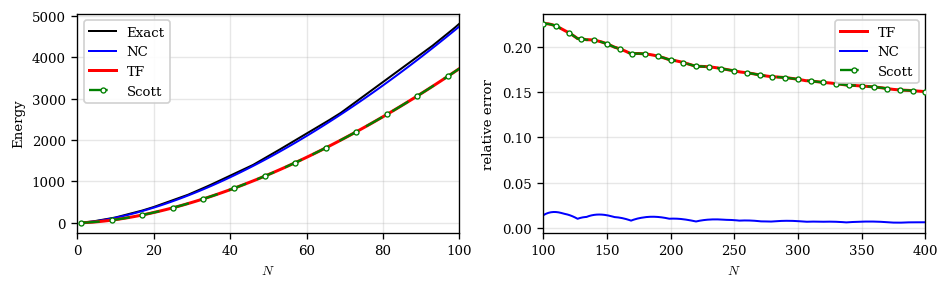}
\includegraphics[
   width=1\linewidth
]{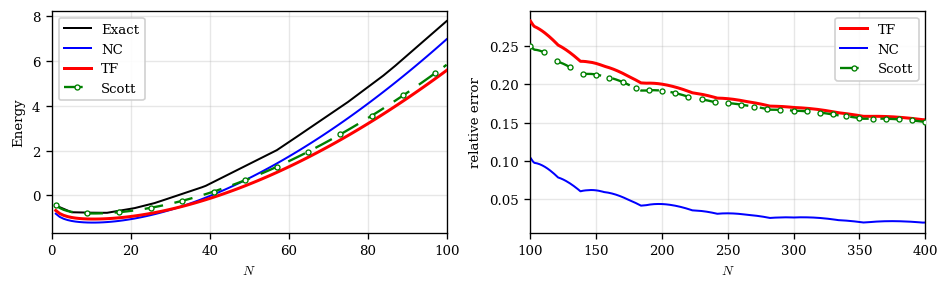}
\captionof{figure}{Energies and relative errors for a Coulomb potential
in a spherical cavity with radius $R=1$ (top) and
$R=20$ (bottom).
For the total energies (left), when $R=1$, the energy
levels are dominated by the wall, and the NC energy
(blue) nearly overlaps the exact energy (black).
The Scott (green) and TF (red) energies deviate from
the exact curve.
For $R=20$, the Scott and TF energies are closer to
the exact energy than the NC energy at small $N$,
while NC becomes more accurate as $N$ increases.
The relative errors (right) are shown in the
wall-dominated region from $N=100$ to $400$.
NC gives significantly smaller relative errors than
the other approximations.
}
\label{fig:coulomb_energy}
\includegraphics[
    width=1\linewidth
]{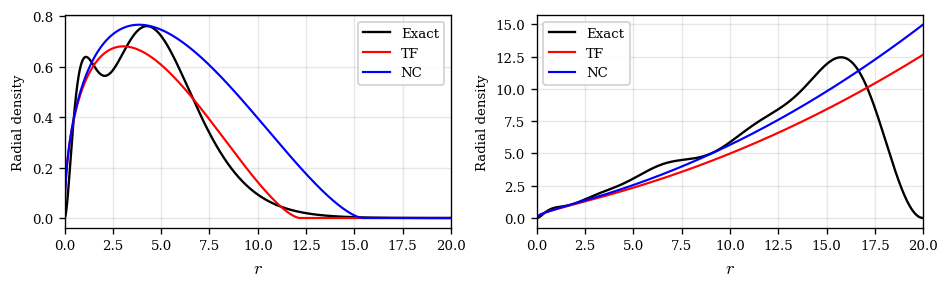}

\captionof{figure}{
Radial densities of Coulomb potential in a spherical cavity with radius $R=20$, with number of particles $N=5$ (left) and $N=110$ (right). For $N<\widetilde N_{\mathrm{switch}}$, the system is dominated by the Coulomb potential, and the normalization correction does not improve the Thomas–Fermi density. In contrast, for $N>\widetilde N_{\mathrm{switch}}$, where the cavity becomes dominant, the normalization-corrected density shows better agreement with the exact density over the bulk of the interior region.
}
\label{fig:coulomb_density}

\end{center}

\clearpage
\twocolumngrid

\bibliography{references_cleaned}

\end{document}


\title{Supplemental Material: Dominance of walls of the
normalization correction for density functionals}

\author{Wenlan Miao$^1$}
\author{Kiril Datchev$^2$}
\author{Adam Wasserman$^{1,3}$} 
\affiliation{$^1$Department of Physics and Astronomy, Purdue University, West Lafayette, IN 47907, USA}

\affiliation{$^2$Department of Mathematics, Purdue University, West Lafayette, IN 47907, USA}

\affiliation{$^3$Department of Chemistry, Purdue University, West Lafayette, IN 47907, USA} 

\maketitle

\tableofcontents

\section{Half P\"oschl--Teller potential}
\subsection{Derivation of $\Delta N$}
We can derive the $\Delta N$ for half P\"oschl--Teller potential
\begin{equation}\label{e:ptdef}
v(x)=\begin{cases}
    -D\,\mathrm{sech}^2x, \quad & \text{when }x\geq0,\\
    \infty,&\text{otherwise}.    
\end{cases}
\end{equation}
From the exact spectrum, let $k=(\lambda-2j+1)$, $\varepsilon_j=-\frac{1}{2}k^2$, then
\begin{equation}
    \varepsilon-v(x)=-\frac{k^2}{2}-D\mathrm{sech}^2x=D\mathrm{sech}^2x-\frac{k^2}{2}
\end{equation}
The phase space integral \cite{Friedrich2017} can be expressed as
\begin{equation}
\int_0^{x_t}\frac{dx}{\pi}
\sqrt{2(\varepsilon-v_D(x))}
=\int_0^{x_t}\frac{dx}{\pi}
\sqrt{2D\,\mathrm{sech}^2x-k^2}=
j-\nu+r(j),
\end{equation}
The classical turning point $x_t$ is determined by
\begin{equation}
2D\,\operatorname{sech}^2 x_t-k^2=0.
\end{equation}
Then,
\begin{equation}
\operatorname{sech}^2 x_t=\frac{k^2}{2D},
\qquad
x_t=\operatorname{arsech}\!\left(\frac{k}{\sqrt{2D}}\right)
=\operatorname{arcosh}\!\left(\frac{\sqrt{2D}}{k}\right).
\end{equation}
Let $y=\tanh x$ and $q= \frac{k}{\sqrt{2D}}$. We can evaluate the phase space integral in term as $\lambda$ and $j$
\begin{equation}
\begin{aligned}
I
&=
\frac1\pi
\int_0^{y_t}
\frac{
\sqrt{2D(1-y^2)-k^2}
}{
1-y^2
}\,dy
\\
&=
\frac{\sqrt{2D}}{\pi}
\int_0^{y_t}
\frac{
\sqrt{(1-q^2)-y^2}
}{
1-y^2
}\,dy\\
&=
\frac{\sqrt{2D}}{\pi}
(1-q^2)
\frac{\pi}{2(1+q)}
\\
&=
\frac{\sqrt{2D}}{2}(1-q)\\
&=
\frac{\sqrt{2D}-k}{2}\\
&=\frac{\sqrt{\lambda(\lambda+1)}-(\lambda-2j+1)}{2}
\end{aligned}
\end{equation}
Expanding for large $\lambda$,
\begin{equation}
\sqrt{\lambda(\lambda+1)}
=
\lambda+\frac12-\frac{1}{8\lambda}
+O(\lambda^{-2}),
\end{equation}
gives
\begin{equation}
I=
j-\frac14-\frac{1}{16\lambda}
+O(\lambda^{-2}).
\end{equation}
We can see the Maslov index \cite{MaslovFedoriuk1981} is $1/4$. Then $$\Delta N=\frac{1}{2}-\nu=\frac{1}{4}$$.
\subsection{Derivation of the expression of relative error}
For $N$ occupied bound orbitals, the exact many-body energy is
\begin{equation}
E(N) = \sum_{n=0}^{N-1} \varepsilon_n^{\mathrm{hw}}
=\lambda N^2-\frac{2}{3}N^3+\frac{\lambda}{2}N+\frac{1}{6}N
\end{equation}
Meanwhile, by solving the Thomas--Fermi equation, we can get the expression of Thomas--Fermi energy.
\begin{equation}
\widetilde{E}(N)
=\lambda N^2-\frac{2}{3}N^3+\frac{\lambda N^2}{\sqrt{\lambda(\lambda+1)}+\lambda}
\end{equation}
Thus, at large $D$,
\begin{equation}
\begin{aligned}
     \widetilde{E}(\widetilde{N})&=\lambda N^2
-\frac{2}{3}N^{3}
+\frac{N\lambda}{2}-\frac{N^2}{2}+\frac{\lambda}{16}-\frac{N}{8}-\frac{1}{96}+\big(\frac{\lambda}{\sqrt{\lambda(\lambda+1)}+\lambda}(\frac{1}{16}+\frac{N}{2}+N^2)\big)\\
&=
\lambda N^2
-\frac{2}{3}N^3
+\frac{N\lambda}{2}
+\frac{\lambda}{16}
+\frac{N}{8}
+\frac{1}{48}
-
\left[
\frac{\lambda}{2(\sqrt{\lambda(\lambda+1)}+\lambda)^2}
\right]
\left(
N^2+\frac{N}{2}+\frac{1}{16}
\right)
\end{aligned}
\end{equation}
the relative difference between the approximate and exact energy are:
\begin{equation}
    \begin{aligned}
        &\widetilde{E}(N)-E(N)=-\frac{\lambda}{2}N+\frac{N^2}{2}-\frac{\lambda N^2}{2(\sqrt{\lambda(\lambda+1)}+\lambda)^2}+O(N)\\
        &\widetilde{E}(\widetilde{N})-E(N)=\frac{\lambda}{16}- \frac{\lambda }{2(\sqrt{\lambda(\lambda+1)}+\lambda)^2}(N^2+\frac{N}{2})-\frac{N}{24}+O(1)
    \end{aligned}
\end{equation}
\begin{equation}
    \begin{aligned}
        &\widetilde{E}(N)-E(N)=-\frac{\lambda}{2}N+\frac{N^2}{2}-\frac{\lambda N^2}{2(\sqrt{\lambda(\lambda+1)}+\lambda)^2}+O(N)\\
        &\widetilde{E}(\widetilde{N})-E(N)=\frac{\lambda}{16}- \frac{\lambda }{2(\sqrt{\lambda(\lambda+1)}+\lambda)^2}(N^2+\frac{N}{2})-\frac{N}{24}+O(1)
    \end{aligned}
    \label{eq:PTDiff}
\end{equation}
So the improvement can be expressed as,
\begin{equation}
    \frac{\widetilde{E}(\widetilde{N})-E(N)}{\widetilde{E}(N)-E(N)}=O\left(\frac{1}{N}\right)
\end{equation}
\begin{figure}[h]
    \centering
    \includegraphics[]{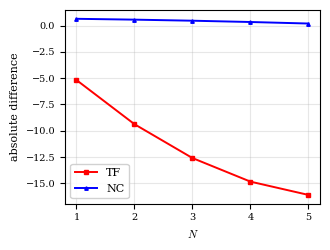}%
    \includegraphics[]{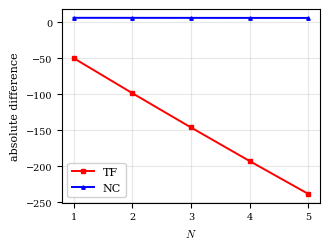}
    \caption{Energy differences for the one-dimensional half
P\"oschl--Teller potential with $\lambda=11$ (left)
and $\lambda=100$ (right).
As predicted by Eq.~\eqref{eq:PTDiff}, the NC energy
difference depends mainly on $\lambda$ and varies
slowly with $N$. The TF energy difference is nearly parabolic in $N$
for small $\lambda$ and becomes nearly linear in $N$
when $\lambda\gg N$.}
    \label{fig:placeholder}
\end{figure}

\begin{figure}[h]
    \centering
    \includegraphics[width=0.5\linewidth]{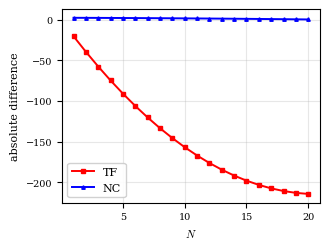}
    \caption{Energy differences for the one-dimensional
half P\"oschl--Teller potential with $\lambda=41$.
The TF energy difference exhibits nearly parabolic
behavior and reaches its minimum at $N=20$,
where all bound states are occupied.}
\label{fig:PT20}
\end{figure}

If only consider first two terms of the relative difference of Thomas--Fermi energy, we find that it reaches
a minimum when $N$ is close to $\lambda/2$,
corresponding to nearly full occupation of the bound
states. This parabolic behavior is more clearly seen
for $\lambda=41$, as shown in Fig.~\ref{fig:PT20}.

\subsection{The relative error under different scaling}
We have three examples of different coupling constants.
First, let $\lambda\sim N^2$, only keep leading term:
\begin{align}
E(N)
&=
N^{4}
-\frac{1}{6}N^{3}
+\frac{1}{6}N,
\\[6pt]
\widetilde{E}(N)
&=
N^{4}
-\frac{2}{3}N^{3}
+\frac{1}{2}N^{2}
+O(1),
\\[6pt]
\widetilde{E}(\widetilde{N})
&=
N^{4}
-\frac{1}{6}N^{3}
+\frac{1}{16}N^{2}
+\frac{1}{8}N
+O(1).
\end{align}
Thus, the relative error of Thomas--Fermi approximation is $O(N^{-1})$ and the error of $\widetilde{E}(\widetilde{N})$ is $O(N^{-2})$.
The Lieb--Simon limit for this case is $N\to \infty$, with $\kappa=\frac{N}{\sqrt{D}}$ fixed \cite{OkuBur-arxiv-21}. To better see the improvement $\Delta N$ brings, the energy needs to be written in terms of $\lambda$ and $\kappa$.
At large $\lambda$, energies can be written as:
\begin{equation}
   \begin{aligned}
    &E(\kappa,N)
=
-\frac{2}{3}N^3
+
\frac{N^2}{2}
\left(
\sqrt{1+\frac{8N^2}{\kappa^2}}-1
\right)
+
\frac{N}{4}
\left(
\sqrt{1+\frac{8N^2}{\kappa^2}}-1
\right)
+
\frac{1}{6}N\\
&=
\left(
\frac{\sqrt{2}}{\kappa}
-\frac{2}{3}
\right)N^3
+
\left(
\frac{1}{\sqrt{2}\kappa}
-\frac{1}{2}
\right)N^2
+
\left(
\frac{\sqrt{2}\kappa}{16}
-\frac{1}{12}
\right)N
+
\frac{\sqrt{2}\kappa}{32}\\
&
-
\frac{\kappa(2N+1)}
{16\sqrt{2}
\left(
\sqrt{1+\frac{8N^2}{\kappa^2}}
+
\frac{2\sqrt{2}}{\kappa}N
\right)^2
}
\\
    &\widetilde{E}(\kappa,N)=(\frac{\sqrt{2}}{\kappa}-\frac{2}{3})N^3\\
    &\widetilde{E}(\kappa,\widetilde{N})=(\frac{\sqrt{2}}{\kappa}-\frac{2}{3})N^3+(\frac{1}{\sqrt{2}\kappa}-\frac{1}{2})N^2+(\frac{1}{8\sqrt{2}\kappa}-\frac{1}{8})N-\frac{1}{96}
    \end{aligned}
\end{equation}
Under this scaling, $N=\kappa\sqrt D$, with fixed $\kappa$. 
The relative error of $\widetilde E(N)$ is of order $O(N^{-1})$, 
whereas that of $\widetilde E(\widetilde N)$ is of order $O(N^{-2})$. Since \(D>2N^2+3N+1\) is required to have \(N\) occupied bound orbitals, 
\[
\kappa < \frac{N}{\sqrt{2N^2+3N+1}} .
\]\\
Letting $\lambda=e^N$, the parameter $D=\lambda(\lambda+1)/2$ grows exponentially with $N$. 
In this limit, the relevant low-lying states are localized near $x=0$, where
\[
D\tanh^2 x \approx D x^2 .
\]
Therefore, the system approaches a half harmonic oscillator with frequency $\sqrt{2D}$.
\begin{equation}
    \begin{aligned}
        &E(N)=e^NN^2+\frac{e^N}{2}N-\frac{2}{3}N^3+\frac{N}{6}\\
        &\widetilde{E}(N)=e^NN^2-\frac{2}{3}N^3+\frac{N^2}{2}-\frac{1}{8}e^{-N}N^2\\
        &\widetilde{E}(\widetilde{N})=e^NN^2+\frac{e^N}{2}N+\frac{e^N}{16}-\frac{2}{3}N^3+O(N)
    \end{aligned}
\end{equation}
Comparing with the $E(N)$ in harmonic oscillator, $\omega=\sqrt{2D}\approx e^N$
\begin{equation}
    \begin{aligned}
        E(N)&=(N^2+\frac{N}{2})e^N\\
        \widetilde E(N)&=N^2e^N\\
        \widetilde E(\widetilde N)&=(N^2+\frac{N}{2}+\frac{1}{16})e^N
    \end{aligned}
\end{equation}

\begin{figure}
    \centering
    \includegraphics[]{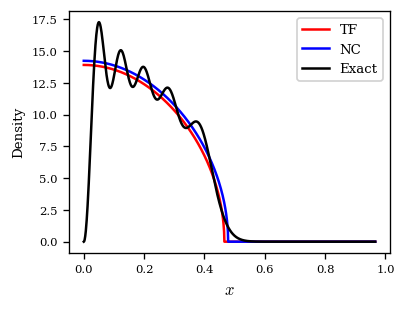}%
    \includegraphics[]{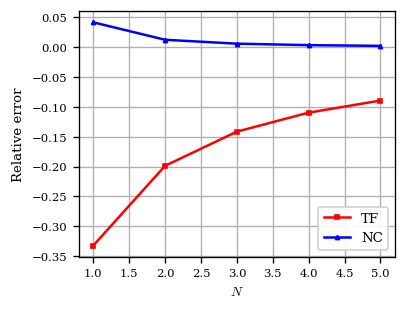}
    \caption{Density (left) and energy relative error (right) of 1D half P\"oschl--Teller potential when $N=5,\lambda=100$. When the potential well is deep, the density looks similar as the half harmonic oscillator. The relative error quickly approach zero even when $N$ is small.}
    \label{fig:PTdensityN=5lambda=100}
\end{figure}

\begin{figure}
    \centering
    \includegraphics[]{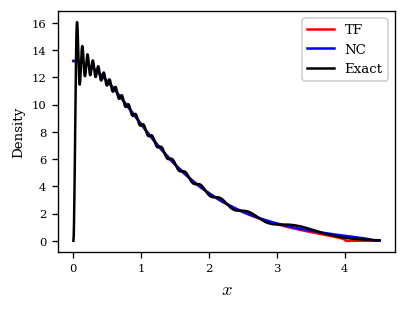}
    \includegraphics[]{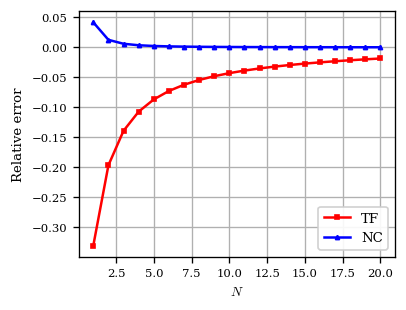}
    \caption{Density and energy relative error of 1D half P\"oschl--Teller potential when $N=20,\lambda=41$}
    \label{fig:PTdensity N-20}
\end{figure}

For $N$ particles, $\lambda=\lfloor 2N-1 \rfloor$. When $\lambda$ is significantly larger than $N$, the density will be similar to the density of the harmonic oscillator. (See Fig. \ref{fig:PTdensityN=5lambda=100})
When $N$ becomes larger, the normalization corrected density and Thomas Fermi density are almost the same except the tail region. (See Fig. \ref{fig:PTdensity N-20}) We can see that the normalization corrected density gives a better approximation to the exact density.
\section{1d general potential}
\subsection{Derivation of the exact energy levels }
 For a Hamiltonian $-\frac 12 \frac {d^2}{dx^2} + v(x)$ in a box $[0,L]$. We require only that
\[
|v(x)| \le \frac A x,
\]
for some $A$.

Assume without loss of generality that all energy levels are positive (we can always add a constant to $v$ to arrange this). For  $\psi$ such that $-\frac 12 \psi'' + v\psi = \mathcal E \psi$ with $\mathcal E >0$, $\psi(0) =0$,  
introduce  Pr\"ufer variables  $u$ and $\varphi$ (these are a kind of polar coordinates in phase space \cite{Bennewitz2020,Kiselev1998}) defined by the equations
\[
 \sqrt {\mathcal E} \psi = u \sin \varphi, \quad \tfrac 1 {\sqrt 2} \psi' = u \cos \varphi, \quad \varphi(0) = 0.
\]
Differentiating the equations, solving for $\varphi'$, and integrating from $0$ to $x$, yields
\begin{equation}\label{e:phiexp}
 \varphi(x) = \sqrt {2\mathcal E}x- \tfrac  {\sqrt 2} {\sqrt {\mathcal E}} \int_0^xv \sin^2 \varphi.
\end{equation}
Apply \eqref{e:phiexp} with $\psi$, $\mathcal E$ replaced by $\psi_j$, $\mathcal E_j$, where $\psi_j$ is the bound state corresponding to energy $\mathcal E_j$, with the energies numbered $\mathcal E_1, \mathcal E_2, \dots$. Then the corresponding $\varphi_j$ obeys 
\begin{equation}\label{e:phijpi}
\varphi_j(L) = j\pi. 
\end{equation}
To show \eqref{e:phijpi}, start with $\varphi_1(L) = \pi$ for the ground state, and use the fact that if $\mathcal E > \widetilde{\mathcal E}$ and $\varphi, \widetilde \varphi$ are the corresponding solutions to \eqref{e:phiexp}, then $\varphi(x)>\widetilde \varphi(x)$ for all $x>0$, which follows from the fact that $w = \varphi - \widetilde \varphi$ obeys $w' > fw$ with $f = -\frac {\sqrt 2}{\sqrt {\widetilde {\mathcal  E}} }(\sin^2\varphi - \sin^2\widetilde\varphi)/(\varphi-\widetilde \varphi) $.
Differentiating the equations, solving for $\varphi'$, and integrating from $0$ to $x$, yields
\begin{equation}\label{e:phiexp}
 \varphi(x) = \sqrt {2\mathcal E}x- \tfrac  {\sqrt 2} {\sqrt {\mathcal E}} \int_0^xv \sin^2 \varphi.
\end{equation}
Solving for $\sqrt{\mathcal E_j}$ gives
\begin{equation}\label{e:ejexp}
 \sqrt {\mathcal E_j} = \frac {\pi j}{2 \sqrt 2 L}\Bigg(1 + \sqrt{1+\frac{8L}{\pi^2 j^2}\int_0^L v \sin^2\varphi_j }\Bigg).
\end{equation}

To bound \eqref{e:ejexp}, solve \eqref{e:phiexp} by iteration: 
\[
u_0(x) = \sqrt{2 \mathcal E} x, \qquad u_{n+1}(x)  = \sqrt {2\mathcal E}x- \tfrac  {\sqrt 2} {\sqrt {\mathcal E}} \int_0^xv \sin^2 u_n.
\]
Then
\[
u_1(x) =  \sqrt {2\mathcal E}x- \tfrac  {\sqrt 2} {\sqrt {\mathcal E}}  \int_0^xv(y)\sin^2 (\sqrt{2\mathcal E}y)\,dy
\]

So,
\[
|u_1(x)-u_0(x)|
\leq \frac{\sqrt{2}}{\sqrt{\mathcal E}}2\mathcal E A
\int_0^x y\,dy
\leq \frac{\sqrt{2}}{\sqrt{\mathcal E}}
\mathcal E A x^2.
\]

Proceed inductively, starting from $|u_n(x) - u_{n-1}(x)| \le C_n x^2$
\begin{align}
u_{n+1} - u_n &=  -\tfrac  {\sqrt 2} {\sqrt {\mathcal E}} \int_0^xv (\sin^2 u_n - \sin^2 u_{n-1}) \\
&=  -\tfrac  {1} {\sqrt {2\mathcal E}} \int_0^xv (\cos (2u_{n-1})  - \cos(2 u_{n}))
\end{align}
and
\[
|\cos (2u_{n-1})  - \cos(2 u_{n})| \le 2|u_n - u_{n-1}| 
\]
So,
\begin{align}
|u_{n+1}(x) - u_n(x)| &\le  \tfrac  {\sqrt 2} {\sqrt {\mathcal E}} \int_0^x v |u_n - u_{n-1}|\\
&\le \tfrac  {\sqrt 2} {\sqrt {\mathcal E}} C_n \int_0^x v(y) y^2\,dy \\
&\le 
\tfrac  {\sqrt 2} {\sqrt {\mathcal E}} C_n A \int_0^x y\,dy = \frac 1 {\sqrt {2\mathcal{E}}} C_n A x^2  
\end{align}
So,
\[C_{n+1}=\frac{1}{\sqrt{2\mathcal{E}}}C_nA,\quad C_1=\frac{\sqrt2}{\sqrt{\mathcal{E}}}\mathcal{E}A\]
Then
\[
|u_2(x) - u_1(x)| \le \frac 1 {\sqrt{2 \mathcal{E}}} {\sqrt {2\mathcal E}}  A  A x^2 = A^2 x^2
\]
and
\[
|u_3(x) - u_2(x)| \le \frac 1 {\sqrt{2\mathcal E}} A^3 x^2,\]
\[\qquad |u_{n+1} - u_n| \le \frac 1 {(2 \mathcal E)^{(n-1)/2}}A^{n+1} x^2
\]
This converges as long as $\mathcal E$ is big enough, which happens for all but finitely many energy levels. That gives
\begin{align}
\varphi(x) &= u_1(x) + \sum_{n=1}^\infty (u_{n+1}(x)-u_n(x)) \\
&= 
\sqrt {2\mathcal E}x- 2\sqrt {2 \mathcal E} \int_0^xv(y)\sin^2 y\,dy+ O(x^2),
\end{align}
uniformly in $\mathcal E$.
Hence
\[
\varphi_j(x) = \sqrt {2\mathcal E_j}x- \frac{\sqrt2}{\sqrt{\mathcal{E}}} \int_0^xv(y)\sin^2 (\sqrt{2\mathcal{E}})y\,dy+ O(x^2)
\]
with the remainder uniform in $j$. In particular,
\begin{equation}
    \begin{aligned}
        \mathrm{sin}^2(\varphi_j(x))&=\mathrm{sin}^{2-\alpha}\mathrm{sin}^{\alpha}\leq \mathrm{sin}^{\alpha}\\
        &=\mathcal{E}_j^{\frac{\alpha}{2}}x^{\alpha}, 0<\alpha<1
    \end{aligned}
\end{equation}

Plugging into  \eqref{e:ejexp} gives
\[
 \sqrt {\mathcal E_j} = \frac {\pi j}{2 \sqrt 2 L}\Bigg(1 + \sqrt{1+\frac{8L}{\pi^2 j^2}\int_0^L O(\mathcal E_j^{\frac{\alpha}{2}} x^{-1}x^{\alpha})} \Bigg).
\]
Since $\int_0^LO(\mathcal{E}_j^{\frac{\alpha}{2}}x^{\alpha-1})=O(j^{\alpha})$, then
\begin{equation}
    \mathcal{E}_j=\frac{\pi^2j^2}{2L^2}+O(j^{\alpha})
\end{equation}
\subsection{Derivation of the TF and NC relative error in repulsive potential}
\label{sec:S2.2}
The TF density is
\[
n^{TF}(x) = \frac{\sqrt 2}\pi \sqrt{(\mu - v(x))_+}
\] 
and 
\[
\int_0^L \Bigg[\frac {\pi^2} 6  (n^{TF}(x))^3 + v(x)n^{TF}(x)\Bigg]dx = \int_0^L \Bigg[\frac {\sqrt 2}{3\pi} (\mu -v(x) )_+^{3/2} + \frac{\sqrt 2 v(x)}\pi \sqrt{(\mu - v(x))_+}   \Bigg]dx
 \] 
\[
=\int_0^L \Bigg[(\frac{\sqrt{2}}{3\pi}-\frac{\sqrt{2}}{\pi})(\mu-v(x))_+^{3/2}+\frac{\sqrt{2}}{\pi}\mu\sqrt{(\mu-v(x))_+}\Bigg]dx
\]
\[
=\int_0^L\Bigg[-\frac{2\sqrt{2}}{3\pi}(\mu-v(x))_+^{3/2}\Bigg]dx+\mu N
\]
 
When $v(x)=0$, $\widetilde{E}(N)$ is
\[
\widetilde{E}(N)=\frac{N^3\pi^2}{6L^2}\]

\[\widetilde{E}(\widetilde{N})=\frac{N^3\pi^2}{6L^2}+\frac{N^2\pi^2}{4L^2}+\frac{N\pi^2}{8L^2}+\frac{\pi^2}{48L^2}
\]

When $v(x)=\frac{A}{x}$, when $\mu>\frac{A}{L}$, the classical allowed region is $[\frac{A}{\mu},L]$
\[
N=\frac{\sqrt{2}}{\pi}\int_{\frac{A}{\mu}}^L \sqrt{\mu-\frac{A}{x}}dx=\frac{\sqrt{2}\big(\sqrt{L\mu(L\mu-A)}-A\mathrm{arctanh}\sqrt{(1-\frac{A}{L\mu})}\big)}{\sqrt{\mu}\pi}
\]
Since the density is monotonically decreasing when $v(x)$ increase, so \[
\frac{\sqrt{2}(\sqrt{L\mu(L\mu-A)}-A\mathrm{arctan}\sqrt{(1-\frac{A}{L\mu})})}{\sqrt{\mu}\pi}\leq N \leq \frac{\sqrt{2}L\sqrt{\mu}}{\pi}
\]
When $\mu \to \infty$, the lower bound becomes \[N=\frac{\sqrt{2}L\sqrt{\mu}}{\pi}+O\left(\frac{\log \mu}{\sqrt{\mu}}\right).\]
Then 
\[\frac{\pi^2N^2}{2L^2}\leq\mu\leq \frac{\pi^2N^2}{2L^2}+O(\log N)\]
Similarly, for fixed $N$, $\widetilde{E}$ grows monotonically when $v(x)$ grows.
So, the upper bound for $\widetilde{E}(N)$ is:
\begin{equation}
\begin{aligned}
\widetilde E(N)
=&\frac{\sqrt{2}}{3\pi}
\int_{\frac{2AL^2}{\pi^2N^2}}^L
\sqrt{\frac{\pi^2N^2}{2L^2}-\frac{A}{x}}\\
&\times\left(
\frac{\pi^2N^2}{2L^2}+\frac{2A}{x}
\right)dx+O(N\log N)\\
=&\frac{\pi^2N^3}{6L^2}
\left[
\left(1-\frac{8AL}{\pi^2N^2}\right)
\sqrt{1-\frac{2AL}{\pi^2N^2}}
\right.\\
&\left.\qquad+
\frac{6AL}{\pi^2N^2}
\operatorname{arctanh}
\sqrt{1-\frac{2AL}{\pi^2N^2}}
\right]
+O(N\log N)
\end{aligned}
\end{equation}

When $N\to\infty$,
\begin{equation}
\begin{aligned}
\widetilde{E}(N)
={}&\frac{\pi^2 N^3}{6L^2}
+\frac{AN}{2L}\log\left(\frac{2\pi^2 N^2}{AL}\right)\\
&-\frac{3AN}{2L}
+\frac{3A^2}{4\pi^2 N}
+O(N\log N)\\
=&\frac{\pi^2N^3}{6L^2}+O(N\mathrm{log}N)
\end{aligned}
\end{equation}

Then, $\widetilde{N}=N+\frac{1}{2}$
\[
\widetilde{E}(\widetilde{N})=\frac{N^3\pi^2}{6L^2}+\frac{N^2\pi^2}{4L^2}+O(N\mathrm{log}N)
\]

When $v(x)$ increase from $0$ to $\frac{A}{x}$, $\widetilde{E}(N)$ will get an extra term from the potential smaller than $O(N\mathrm{log}N)$, thus, the first two terms of $\widetilde{E}(\widetilde{N})$ will always be $\frac{N^3\pi^2}{6L^2}+\frac{N^2\pi^2}{4L^2}$. 

\[
\mathcal{E}_j=\frac{\pi^2j^2}{2L^2}(1+O(j^{-(2-\alpha)}))
\]
The total exact energy is:
\[
E(N)=\sum_{j=1}^{N}\mathcal{E}_j=\frac{N^3\pi^2}{6L^2}+\frac{N^2\pi^2}{4L^2}+O(N^{1+\alpha})
\]
When $0<\alpha<1$,
\[
\frac{\widetilde{E}(\widetilde{N})-E(N)}{\widetilde{E}(N)-E(N)}=O(N^{\alpha-1})
\]
when $\alpha \to0$, this ratio will close to $O(N^{-1})$
Thus the leading term of Thomas--Fermi energy will be the energy for particles in a box and the terms from repulsive potential become lower orders.
\subsection{Numerical solution for 1d potential}
We numerically solve the one-dimensional Schr\"odinger equation
\begin{equation}
    -\frac{1}{2}\frac{d^2\phi}{dx^2}
    + V(x)\phi(x) = E\phi(x),
    \qquad \phi(0)=\phi(L)=0.
\end{equation}
To this end, we discretize the interval $(0,L)$ using a 
uniform grid $x_i=ih$ with step size $h=L/M$ for 
$i=1,\ldots,M-1$, excluding the boundary points. 
The second derivative is approximated by the central 
difference formula
\begin{equation}
    \frac{d^2\phi}{dx^2}(x_i)
    \approx
    \frac{\phi_{i+1}-2\phi_i+\phi_{i-1}}{h^2}.
\end{equation}
This leads to a tridiagonal matrix eigenvalue problem
$H\boldsymbol{\phi}=E\boldsymbol{\phi}$, where the
Hamiltonian matrix has diagonal elements
\begin{equation}
    H_{ii}=\frac{1}{h^2}+V(x_i),
\end{equation}
and off-diagonal elements
\begin{equation}
    H_{i,i\pm1}=-\frac{1}{2h^2}.
\end{equation}
The resulting symmetric tridiagonal matrix is diagonalized
numerically using \texttt{scipy.linalg.eigh\_tridiagonal}
to obtain the lowest $N$ eigenvalues. The Dirichlet boundary
conditions are imposed by setting $\phi_0=\phi_M=0$.
\newpage
\section{Energy expressions of Hemisphere}
Suppose $N$ particles filled $l$ energy levels, at $N_l$th energy level, there are $f$ particles, the total energy is:
\begin{equation}
\begin{aligned}
    E(N)&=\sum_1^{l-1}\frac{i^2(i+1)}{2R^2}+f\frac{l(l+1)}{2R^2}\\
    &=\frac{(l-1)(l+1)(3l-2)}{24R^2}+f\frac{l(l+1)}{2R^2}
    \end{aligned}
    \end{equation}
Since $N=\sum_1^{l-1} i+f=l(l-1)/2+f$, $l=\frac{1+\sqrt{1+8(N-f)}}{2}$, we can write $E(N)$ interms of $N$ and $f$
\begin{equation}
\begin{aligned}
    E(N,f)&=\frac{-3f^2+N(3N+\sqrt{1-8f+8N})+f(3+2\sqrt{1-8f+8N})}{6R^2}\\
    &=\frac{N^2}{2R^2}+\frac{\sqrt{2}}{3R^2}N^{3/2}(1+\frac{2f}{N})(\sqrt{1+\frac{1-8f}{8N}})+\frac{f(1-f)}{2R^2}\\
    &=\frac{N^2}{2R^2}+\frac{\sqrt{2}N^{3/2}}{3R^2}+\frac{\sqrt{2}}{3R^2}N^{3/2}\big[(1+\frac{2f}{N})(\sqrt{1+\frac{1-8f}{8N}})-1\big]+\frac{f(1-f)}{2R^2},  1\leq f \leq l
    \end{aligned}
\end{equation}
$l$ can be  written as function of $N$. Since
\begin{equation}
    \frac{l(l-1)}{2}<  N\leq \frac{l(l+1)}{2}
\end{equation}
$l$ satisfies
\begin{equation}
    \frac{\sqrt{8N+1}-1}{2}\leq l\leq \frac{\sqrt{8N+1}+1}{2}
\end{equation}
Thus, $l=\lceil\frac{\sqrt{8N+1}-1}{2}\rceil $.
Define the remainder
\begin{equation}
r(N,f)
=
\frac{\sqrt{2}}{3R^2}N^{3/2}
\left[
\left(1+\frac{2f}{N}\right)
\sqrt{1+\frac{1-8f}{8N}}
-1
\right]
+
\frac{f(1-f)}{2R^2}.
\end{equation}
At the beginning of each shell, $f=1$, and the remainder becomes
\begin{equation}
r(N,1)
=
\frac{\sqrt{2}}{3R^2}N^{3/2}
\left[
\left(1+\frac{2}{N}\right)
\sqrt{1-\frac{7}{8N}}
-1
\right].
\end{equation}
For a completely filled shell, $f=l$, where
\begin{equation}
N=\frac{l(l+1)}{2}.
\end{equation}
Substituting this relation into the general remainder gives
\begin{equation}
r(N,l)
=
\frac{\sqrt{2}}{3R^2}N^{3/2}
\left(
\sqrt{1+\frac{1}{8N}}-1
\right),
\end{equation}
The Thomas--Fermi energy is:
\begin{equation}
    \widetilde{E}(N)=\frac{1}{2R^2}N^2
\end{equation}
With $\Delta N=\frac{\sqrt{2}}{3}N^{\frac{1}{2}}$, the normalization corrected energy can be written as:
\begin{equation}
\widetilde{E}(\widetilde{N})=\frac{1}{2R^2}N^2+\frac{\sqrt{2}}{3R^2}N^{\frac{3}{2}}+\frac{1}{9R^2}N
\end{equation}
The energy difference are:
\begin{equation}
    \begin{aligned}
        &\widetilde{E}(N)=\frac{\sqrt{2}N^{\frac{3}{2}}}{3R^2}+r(N,l)\\
        &\widetilde{E}(\widetilde{N})=\frac{1}{9R}N+r(N,l)
    \end{aligned}
    \label{e:hemispherediff}
\end{equation}
\begin{figure}
    \centering
    \includegraphics[width=0.5\linewidth]{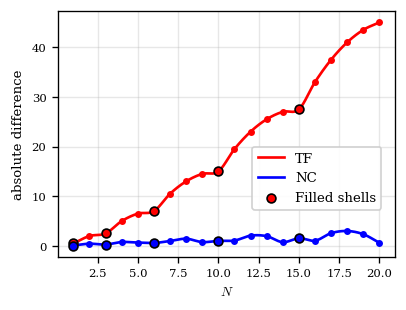}
    \caption{Energy differences for a hemisphere ($R=1$).
As predicted by \eqref{e:hemispherediff}, both TF and NC energy
differences exhibit oscillations associated with
shell filling. The TF energy difference grows
as $N^{3/2}$, whereas the NC energy difference
grows approximately linearly with $N$.
The circles with black outlines indicate
filled shells.}
    \label{fig:placeholder}
\end{figure}
\newpage

\section{Coulomb in a spherical box}
\subsection{Numerical solution of energy levels}
We consider the radial Schrödinger equation
\begin{equation}
u''(r) + \left[-\kappa^2 + \frac{2}{r} - \frac{l(l+1)}{r^2} \right] u(r) = 0,
\qquad E = -\frac{\kappa^2}{2}.
\end{equation}
We numerically solve the radial Schrödinger equation in a spherical cavity with a Coulomb potential,
\begin{equation}
-\frac{1}{2}\frac{d^2 u}{dr^2}
+ \left[
\frac{l(l+1)}{2r^2} - \frac{1}{r}
\right] u(r)
= E\, u(r),
\quad u(0)=0,\; u(R)=0.
\end{equation}
To this end, we discretize the interval $(0,R)$ using a uniform grid $r_i = i h$ with step size $h = R/N$ for $i=1,\dots,N-1$, excluding the boundary points. The second derivative is approximated by the central difference formula
\begin{equation}
\frac{d^2 u}{dr^2}(r_i)
\approx
\frac{u_{i+1} - 2u_i + u_{i-1}}{h^2}.
\end{equation}
This leads to a tridiagonal matrix eigenvalue problem $H \mathbf{u} = E \mathbf{u}$, where the Hamiltonian matrix has diagonal elements
\begin{equation}
H_{ii} = \frac{1}{h^2} + \frac{l(l+1)}{2r_i^2} - \frac{1}{r_i},
\end{equation}
and off-diagonal elements
\begin{equation}
H_{i,i\pm1} = -\frac{1}{2h^2}.
\end{equation}
The resulting symmetric tridiagonal matrix is diagonalized numerically (e.g.\ using \texttt{scipy.linalg.eigh\_tridiagonal}) to obtain the lowest eigenvalues and eigenfunctions. The boundary conditions are enforced implicitly by the exclusion of $r=0$ and the truncation at $r=R$.The eigenvalues are determined by the angular momentum quantum number \(l\) and the radial quantum number \(n_{r_l}\). To construct the full spectrum, each eigenvalue \(\varepsilon_{n_r}\) is included with its angular momentum degeneracy \(2l+1\). The resulting energy levels are then sorted in ascending order, and the lowest \(N\) states are selected.  
\subsection{Derivation of the Thomas--Fermi approximation}
When $\mu<0$, the classical allowed region $r\in [0,-\frac{Z}{\mu}]$ is within the boundary.
\begin{equation}
    \widetilde{E}(N)=-\frac{(6\sqrt{2})^{1/3}}{2}Z^2N^{\frac{1}{3}}+\frac{NZ}{R}
\end{equation}
When $\mu>0,r\in[0,R]$, let $a=\frac{Z}{R}-\mu$. Then $\widetilde{E}(N)$ satisfies following equations:
\begin{equation}
    \begin{aligned}
         &N(\mu)=\frac{-6 Z^3 \tan ^{-1}\left(\sqrt{\frac{Z}{a R}-1}\right)-2 R (2 a R-3 Z) (4 a R-Z)
   \sqrt{\frac{a (Z-a R)}{R}}+3 \pi  Z^3}{18 \sqrt{2} \pi  a^{3/2}}\\
   &n(\mathbf{r})=\frac{[2(\mu+\frac{Z}{\mathbf{r}}-\frac{Z}{R})]^{\frac{3}{2}}}{6\pi^2},\ r\in[0,R]\\
   &\widetilde{E}(N)=\frac{3}{10}(6\pi^2)^{\frac{2}{3}}\int n(\mathbf{r})^{\frac{5}{3}}d\mathbf{r}+\int v(\mathbf{r})n(\mathbf{r})d\mathbf{r}
    \end{aligned}
\end{equation}
For $\mu>0$, the expression for $N(\mu)$ changes:
\begin{equation}
    N=\frac{8 \sqrt{\mu ^5 R^5 (\mu  R+Z)}-3 Z^3 \coth ^{-1}\left(\sqrt{\frac{Z}{\mu 
   R}+1}\right)+Z \sqrt{\mu  R (\mu  R+Z)} (14 \mu  R+3 Z)}{9 \sqrt{2} \pi  \mu ^{3/2}}
\end{equation}
In the large-$\mu$ limit, the Coulomb term becomes subleading,
and the leading TF asymptotics reduce to those of the 3d empty cavity. Then let $\Delta N=\frac{1}{8}(\frac{9\pi}{2})^{\frac{2}{3}}N^\frac{2}{3}$
\begin{figure}[h]
    \centering
    \includegraphics[width=1\linewidth]{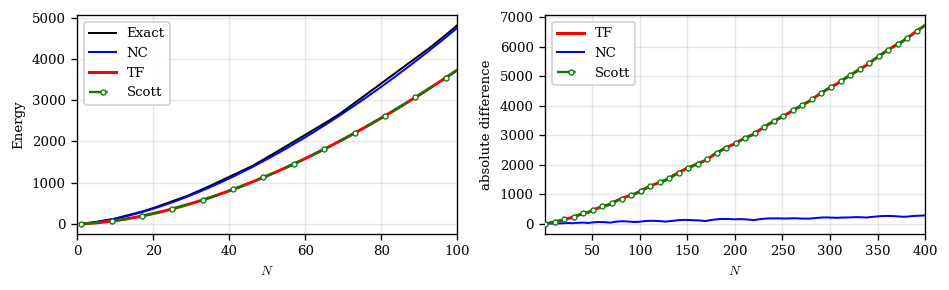}
    \includegraphics[width=1\linewidth]{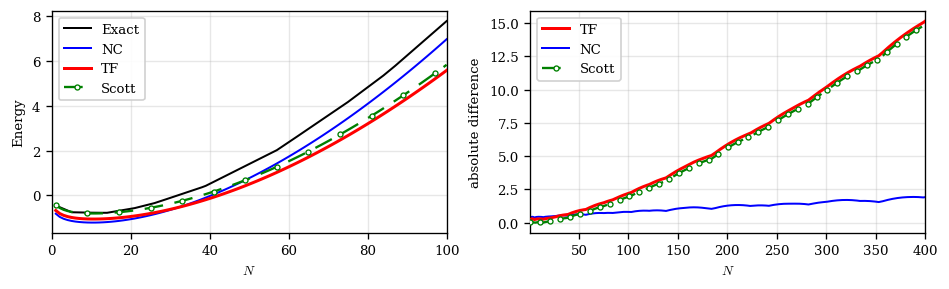}
    \caption{Energy differences for a Coulomb potential in a
spherical box with $R=1$ (top) and $R=20$ (bottom).
As $N$ increases, the magnitudes of the TF (red)
and Scott (green) energy differences increase rapidly,
while that of the NC (blue) energy difference
increases much more slowly.}
    \label{fig:placeholder}
\end{figure}
\subsection{Bonus: 1d shifted Harmonic Oscillator}
This is a simpler example of the $N_{\rm switch}$ phenomenon than the Coulomb in a spherical box.
Let $\Omega=(0,\infty)$,$$v(x)=\begin{cases}
    \frac{1}{2}\omega^2(x-R)^2,\ &x\in \Omega\\
    \infty,&\rm otherwise
\end{cases}$$
\begin{figure}[h]
    \centering
    \includegraphics[width=0.4\linewidth]{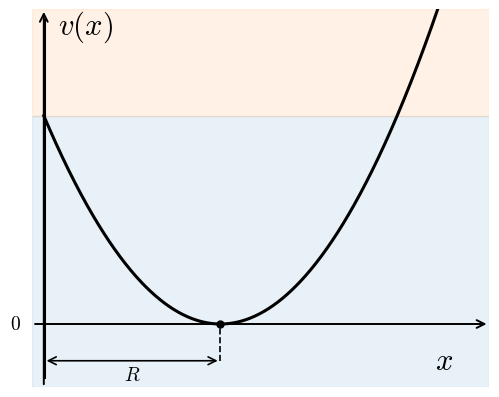}
    \caption{Shifted Harmonic potential. The wall dominated region is in orange, the harmonic potential dominated region is in blue.}
    \label{fig:placeholder}
\end{figure}
In this case, we can see the the role of the boundary is determined by the relation between $R$ and the classical turning points. Let $a=\frac{\sqrt{2\mu}}{\omega}$, when $R>a$, there's no wall in the region $x\in[R-a,R+a]$. 
For $R<a$, the classically allowed region is truncated by the wall,
and the TF quantities satisfy
\begin{equation}
    \begin{aligned}
         &N(\mu) = \frac{\omega}{\pi} \left( \frac{\pi a(\mu)^2}{4} + \frac{1}{2} R \sqrt{a(\mu)^2 - R^2} + \frac{a(\mu)^2}{2} \arcsin \frac{R}{a(\mu)} \right)\\
         &n(x)=\frac{\sqrt{2}}{\pi}\sqrt{\mu(N)-\frac{1}{2}\omega^2(x-R)^2}\\
         &\widetilde{E}(N)=\int_{0}^{R+a}\frac{\pi^2}{6}n(x)^3+\frac{1}{2}\omega^2(x-R)^2n(x)dx     
    \end{aligned}
\end{equation}
At $R=a$, $N_{\rm switch}=\frac{\omega R^2}{2}$. For fixed $R$, when $N<N_{\rm switch}$, there is no effect of the boundary in this system. When $N>N_{\rm switch}$, the effect of boundary comes into play. As a result, we can see after applying $\Delta N=\frac{1}{4}$, the $\widetilde{E}(\widetilde{N})$ performs better shortly after $N_{\rm switch}$ 
\begin{figure}[H]
    \centering
    \includegraphics[width=0.95\linewidth]{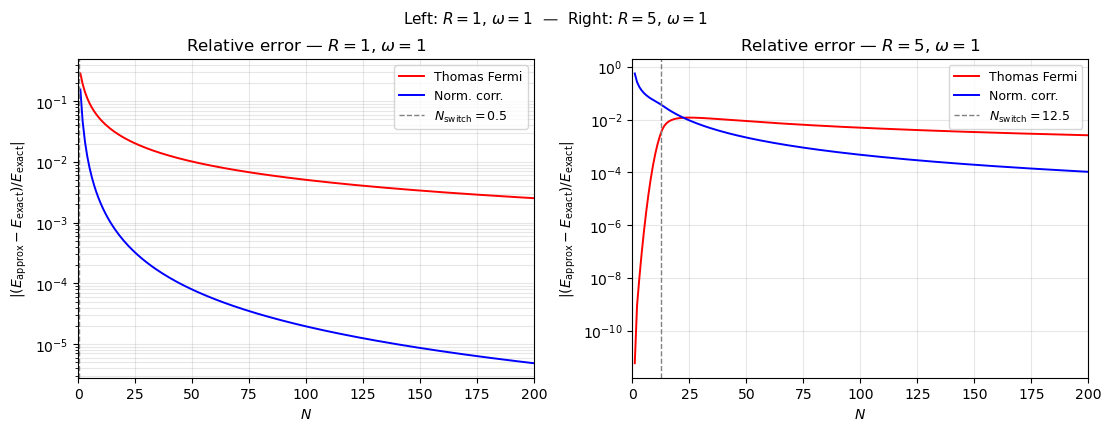}
    \caption{Relative errors for the one-dimensional shifted
harmonic oscillator with $R=1$ (left) and $R=5$
(right). As in the case of the Coulomb potential
in a spherical box, this system shows a
competition between the potential and the wall,
characterized by $\widetilde{N}_{\rm switch}$.
For $R=1$, the wall dominates, and NC reduces
the relative error by roughly two orders of
magnitude at large $N$. For $R=5$, NC eventually
outperforms TF when $N>\widetilde{N}_{\rm switch}$}
    \label{fig:placeholder}
\end{figure}

\bibliography{references_cleaned}